\documentclass[sigconf]{acmart}

\setkeys{acmart.cls}{nonacm=true}

\setcopyright{cc}
\setcctype{by-nc-nd}

\begin{document}

\title{Fully-Private Multi-Party Computation}
\subtitle{or, which Function should be Computed?}

\author{Yvo Desmedt}
\orcid{0000-0002-6679-7484}
\affiliation{%
  \institution{The University of Texas at Dallas}
  \city{Richardson}
  \state{TX}
  \country{USA}}
\email{yvo.desmedt@utdallas.edu}

\author{Arash Shaghaghi}
\orcid{0000-0001-6630-9519}
\affiliation{%
  \institution{UNSW Sydney}
  \city{Sydney}
  \country{Australia}}
\email{a.shaghaghi@unsw.edu.au}

\renewcommand{\shortauthors}{Desmedt and Shaghaghi}

\thanks{This is the authors' final draft (author version) of a paper
  accepted to the New Security Paradigms Workshop (NSPW~'26),
  September 27--30, 2026, Sooke, BC, Canada.}

\begin{abstract}
Secure Multi-Party Computation (MPC) allows parties who do not trust
each other to compute a function of their private inputs, such that
each learns the output and nothing else. After four decades the
theory is mature and real systems are in production. Yet MPC assumes
that the parties have already agreed on which function $f$ to
compute, and is silent on how they agreed. In the cooperative
deployments where MPC runs today, that agreement is the product of
joint governance, and it is cheap. We argue that in adversarial
settings, where the choice of function is itself sensitive, this
step is not incidental: it belongs inside the security model.

In real interactions parties do not arrive with a single function in
mind: each carries a \emph{family} of functions it would be willing
to compute, ranked by preferences that are \emph{relative},
depending on who the counterparty is. The family and its ranking
are themselves sensitive, and the adversary they must be hidden from
is the counterparty, the same party one has to cooperate with to get
any output. Discussing them in the open leaks information, and
Private Set Intersection (PSI) is, we argue, the wrong shape of
primitive for the task. We propose Fully-Private MPC
(\textsc{fpmpc}), in which the families, the rankings, and the
selection of the function are part of the security model, and in
which the protocol transcript adds no information about the selected
function beyond what the delivered output already implies. A party
that is unwilling can refuse without deviating from the protocol. We
explain how \textsc{fpmpc} can be obtained from current MPC
techniques, motivate it with a calendar example and with sketches of
further applications, among them coordinated vulnerability
disclosure and threat-intelligence sharing, discuss settings that
rely on a mediator today, and list open problems. The contribution
is the reframing; the cryptographic mechanics are deliberately
secondary.
\end{abstract}

\keywords{secure multi-party computation, function selection,
  negotiation, threat model, mediation}

\maketitle

\section{Introduction}
\label{sec:intro}
Secure Multi-Party Computation (MPC)\footnote{Older literature uses
the acronyms SMC or SMPC.} addresses the following problem. Several parties
each hold a private input and want the result of a joint computation
on these inputs, without showing their inputs to each other. The
classic example is Yao's two millionaires, who want to know which of
them is richer while neither reveals how much they
own~\cite{Yao82a}. A helpful picture is a trusted person to whom
every party whispers its input and who announces only the result.
MPC gives the same result without such a person. It has been used,
for instance, to run an auction among Danish sugar-beet
farmers~\cite{bogetoft-sugarbeet} and to measure the gender pay gap
across Boston employers without any employer disclosing its
payroll~\cite{boston-paygap}. The mathematics is well understood,
real systems are in production, and deployments have grown year on
year~\cite{smart-queue}.

We start by explaining, from a high level viewpoint, some of the
concepts in cryptography that we need, and what the state of the art
definition of MPC is. We then highlight a fundamental weakness with
the execution of the concept: how the function to be computed is
chosen. This weakness implies the need for a paradigm shift. In
this introduction we avoid too technical details, which we postpone
till later sections.

\subsection{Basic concepts in modern cryptography}
Today we distinguish between \emph{conditional} and
\emph{unconditional} security. We need the distinction because the
techniques used for MPC depend heavily on which of the two is wanted
(Section~\ref{sec:MPC-techniques}), and so does the need for a third
party (Section~\ref{sec:mediation}). \emph{Conditionally secure} systems have been around for more than
2,000 years. They need \emph{unproven} computational complexity
assumptions. Historical and heuristic cryptosystems assume the
cryptosystem itself to be secure. Since around 1980 (see
e.g.,~\cite{Rabin79,GoldwasserMicali82}) we have \emph{so called
proven secure} cryptosystems. They too rely on unproven
computational complexity assumptions. The popular press usually
refers to the problem of factoring large integers on a
classical\footnote{A quantum computer is non-classical.} computer as
an assumed hard problem, although it is rarely used by the crypto
community to achieve proven security.

\emph{Unconditionally secure} systems go back to the
one-time-pad~\cite{Vernam26}, which was proven to be unbreakable by
Shannon~\cite{Shannon49}. Note that one needs to assume that
Einstein is wrong, since his viewpoint was that everything is
deterministic. In order to achieve unconditional security, we need
to be able to extract good randomness from nature, which researchers
in quantum physics regard as very reasonable.

\subsection{The modern definition of MPC}
\label{sec:def}
To maintain a high level description, we avoid a technical
definition. A multi-party \emph{computation} is
defined~\cite{Yao82a} as the
execution of a distributed computation by $n$
parties\footnote{We silently assume that the parties use Interactive
Turing Machines, as defined by Goldwasser, Micali, and
Rackoff~\cite{GMR89}. Each of these machines has a random tape, so
any output or computation done by a party might depend on the random
bits on that tape. This is why the randomness of a party is not
stated as an extra input.} $P_i$ of
$f(x_1,x_2,\ldots,x_n)$, $f$ a \emph{function}, where $P_i$'s input
is $x_i$. In the original definition, all parties will obtain the
output. Such a computation is \emph{secure} if, despite the fact
that $P_i$'s input $x_i$ is secret, \emph{nothing should leak} about
it to an \emph{adversary}, except what logically follows about $x_i$
from the output $f(x_1,x_2,\ldots,x_n)$. To illustrate ``logically
follows'', consider the logical AND. When the output is one, then
all inputs must be one.

We now explain the concept of adversary. First, all outsiders are
adversaries. Besides outsiders, subsets of insiders could be part
of the adversary, formally called an Adversary
Structure~\cite{HirtMaurer00}. Often one assumes that any $t$
parties might collude as adversaries.

One type of adversary is the \emph{passive or curious}
one,\footnote{We avoid the contradictory jargon of semi-honest to
describe these adversaries.} who will execute the specified computer
program (their part of the protocol), but will eavesdrop on the
communication to try to learn something about the other inputs to
the function. The second type of adversary is called \emph{active}.
In this case, a dishonest party does not have to follow the
protocol. In particular it is allowed to \emph{halt prematurely}.

The techniques needed to make MPC secure against an active adversary
are much more complex. Therefore we focus in this text on a passive
(curious) adversary. Note that adapting protocols that are secure
against a passive adversary to make them also secure against an
active one can be done by using standard techniques, which we
briefly survey in Section~\ref{sec:MPC-techniques}. MPC can be achieved with a conditional
or an unconditional security level; Section~\ref{sec:MPC-techniques} also
surveys the techniques used for both.

\subsection{The need for a paradigm shift}
When using MPC, one assumes that the parties have agreed on
executing a function $f$. This approach ignores
completely how the parties agreed on that. We state the assumption
explicitly, so that the rest of the paper can say where it fails:
\begin{quote}
\emph{Standard MPC assumes that the function $f$ to be computed is
common knowledge to all parties before the protocol begins, and
that selecting $f$ is therefore not part of the protocol.}
\end{quote}
In the millionaires' problem the assumption is natural: the function
(``who has more money'') is given by the scenario. In the
cooperative deployments where MPC runs today it is satisfied, at
length and out of band, by joint governance (Section~\ref{sec:regimes}).
In the adversarial interactions this paper targets, where the choice
of function is itself sensitive, it fails. There the issue seems
easy to address, by running a preliminary protocol in which parties
discuss functions and then agree on what to run. We will show
(Section~\ref{sec:calendar}) that this approach however leaks
information, and that we need a true paradigm shift to deal with
this. Parties
arrive with a \emph{family} of functions they would be willing to
compute, ranked by preferences, and what a party is willing to
compute tells the other side something it can use.
We are used to assuming that the choice of $f$ is transparent. We
ask whether that is required.

Note that in many circumstances some parties are not willing to
execute a function proposed by others. In some extreme
circumstances any function proposed by the other party will be
rejected because it comes from the other party! Our paradigm shift
will allow us to deal with this, at least to some extent.

\subsection{High level description of our approach}
For simplicity assume we have two parties. We use current MPC in a
Klein bottle approach,\footnote{A Klein bottle is a closed surface
that has no separate inside and outside.} to boost it so that it
incorporates the secret selection of $f$ and the evaluation of $f$,
keeping $f$ secret. By this we mean that MPC is applied to itself:
the choice of $f$, which standard MPC leaves outside the protocol,
is made inside it. Instead of considering a single function, we
allow each party to have several functions it is willing to execute,
and to rank these. The protocol selects a secret function, chosen
based on the rankings, using partial orders and randomness provided
by the parties. The selected function is then executed for the
inputs. If no function is acceptable to both parties, none is
computed, and a party that refuses in this way has not deviated from
the protocol. For more details see Sections~\ref{sec:fpmpc}
and~\ref{sec:tech-secret-f}. We call the result Fully-Private MPC
(\textsc{fpmpc}).

\paragraph{Mediators.}
When two parties cannot negotiate in the open, they often turn to a
mediator whom both trust. The mediator then holds the
sensitive data of both, and may pass on too much of it or too
little. Do we want mediators to hold sensitive data, or to transfer
it? Our approach is a mechanism that avoids giving a mediator even
nominal insight. Besides the calendar, which we use as a motivating
example, potential applications therefore include circumstances
where mediation is used today, such as real estate and inheritance
disputes (Section~\ref{sec:mediation}).

\paragraph{What we claim, and what we do not.}
The shift is, at its sharpest, a threat-model move. The
policy governing which function a party will compute, i.e., its
family of acceptable functions and the ranking on it, is itself
sensitive and must be hidden from the counterparty. The adversary
in this setting is the negotiating counterparty, the same party one
must cooperate with to get any output at all (Section~\ref{sec:fpmpc}). We
do not claim that the MPC literature is wrong: the constructions
work, their proofs hold, and \textsc{fpmpc} inherits them. We claim it is
\emph{oversimplified}: its central assumption (a public, agreed $f$)
has made the field solve half the problem at considerable depth
while leaving the other half largely unattended. Nor do we claim
that Private Set Intersection (PSI), the seemingly natural fix, is
useless (Section~\ref{sec:psi}), that mechanism-design
treatments of MPC have nothing to contribute, or that access-control
and policy languages already solve the problem: they leak the
policies themselves (Section~\ref{sec:related}). We give no new protocol
and no implementation. We explain how the selection step can be
brought inside the security model with the techniques that exist.

\paragraph{Roadmap.}
Section~\ref{sec:calendar} works through the calendar example,
and Section~\ref{sec:psi} explains why PSI is the wrong primitive.
Section~\ref{sec:fpmpc} proposes \textsc{fpmpc}, and Section~\ref{sec:tech} explains how
to obtain it from current MPC techniques. Section~\ref{sec:apps} sketches
further applications. Sections~\ref{sec:leakage}
to~\ref{sec:open} treat leakage, consequences, related work, and
open problems.

\section{Calendar: Many Functions, Ranked, Relative}
\label{sec:calendar}
We illustrate the shift with a deliberately mundane example.
The example is a model organism, fully specifiable and universally
familiar, not the value case: in most workplaces calendar
preferences are not sensitive, and where they are (a workplace in
which guarding one's evenings reads as disloyalty), the sensitivity
is itself pair-relative. The stakes arrive with Section~\ref{sec:apps}.

Calendar tools are among the most used apps today. Microsoft's
calendar does not use MPC: its Scheduling Assistant shows the
organizer of a meeting when each invited person is free or
busy.\footnote{\url{https://support.microsoft.com/en-US/Outlook/using-the-scheduling-assistant-in-outlook-on-the-web}}
In the terms used below, the tool has chosen the function for its
users, and it has chosen a revealing one. We consider instead two
parties who wish to schedule a meeting. Each holds a private
calendar (a set of availabilities over some horizon)\footnote{Although
unrelated to the main ideas put forward in this paper, the input in
this context should only consist of information about open slots and
not of the party's full calendar.} and wants to agree on a time
without revealing more about the calendar than is strictly
necessary.

\subsection{Many candidate functions, not one}
Following the standard MPC reflex one might propose: ``compute the
intersection of the two availability sets, then pick a time.'' This
is only one of many functions the two parties might compute on their
joint calendars. A non-exhaustive list:
\begin{itemize}
\item $f_{\cap}$: return the full intersection of availabilities.
\item $f_{\textrm{rand}\cap}$: return a uniformly random element of
  the intersection (with both parties contributing randomness).
  This leaks differently: randomizing is a simple mechanism against
  an inference attack in which an adversary who repeatedly schedules
  tries to learn the counterparty's full availability.
\item $f_{\cap, \textrm{biz-hours}}$,
  $f_{\cap, \overline{\textrm{Sun}}}$,
  $f_{\cap, \textrm{no-teach}_A}$: the intersection restricted to
  business hours, excluding Sundays, or excluding days on which
  party $A$ teaches.
\item $f_{\textrm{first-pref}_A}$: the highest-preference time for
  $A$ within the intersection (preferences private to $A$).
\item $f_{\textrm{weighted}}$: a preference-weighted selection that
  combines both parties' rankings.
\item $f_{\textrm{yes-but-inconvenient}}$: returns either a time, or
  the signal ``yes a time exists but is inconvenient for at least
  one party.'' The output structure itself encodes a choice
  about what to reveal.
\end{itemize}
\noindent Each of these is a legitimate candidate. Each leaks
differently. None of them is privileged a priori as ``\emph{the}
function.'' The standard MPC framing offers no machinery for
choosing.

\paragraph{The list is cooperative; the family need not be.}
Every candidate above is cooperative: each aims at scheduling while
controlling what is revealed. The framework places no such
requirement on the family $\mathcal{F}_A$ of functions that party
$A$ is willing to compute. A family can equally contain functions
that the other party might not accept, the extreme case
being the identity function $f(x_A, x_B) = (x_A, x_B)$, which
discloses both calendars in full. Only functions in
$\mathcal{F}_{AB} = \mathcal{F}_A \cap \mathcal{F}_B$ survive
negotiation, so extractive proposals are filtered out by the
negotiation step itself.

\subsection{Preferences are partial orders, not totals}
Each party has, on their own family of acceptable functions, a
ranking. The ranking is not in general a total order: ``a slot in
business hours'' and ``a slot on a day without teaching'' may be
incomparable; ``a random slot from the intersection'' and ``my
first-preference slot'' may be incomparable, depending on what one
is willing to leak. A
partial order is the appropriate structure. A protocol that ignores
these rankings, for instance MPC for $f_{\cap}$ followed by an
arbitrary pick, will not necessarily schedule the meeting at a
convenient time.

\subsection{Preferences are relative}
\label{sec:relative}
This is the observation we wish to flag as central, and as
under-recognized in the cryptographic literature. A party's
preference ordering on its own willingness family is not absolute:
\emph{it depends on who the counterparty is}.

The clearest illustration is meeting with a senior figure. If
party $A$ is scheduling a meeting with their dean, $A$'s
``available'' set effectively expands. Times $A$ would refuse for
a colleague meeting become acceptable, and the ranking shifts
toward maximum accommodation. If $A$ is scheduling with a student,
the ranking favors $A$'s own convenience. What $A$ is willing to
compute, and how $A$ ranks it, is therefore parametrized by the
counterparty $B$; Section~\ref{sec:fpmpc} makes this explicit in the
notation.

A sharper case: holidays are usually treated as absolute. Yet Nobel
laureates have on several occasions taken the prize-announcement
phone call on holiday. An absolute, counterparty-independent
willingness family is a modeling convenience, not a property of how
real parties behave.

Outside cryptography the observation is well developed.
Nissenbaum's contextual integrity holds that informational norms
are indexed to contexts and actors, so that a flow appropriate in
one relationship is a violation in
another~\cite{nissenbaum04}; a willingness family is, in those
terms, a set of transmission principles indexed by actor and
context. We take up the connection, and what it supplies that our
formalism currently lacks, in Section~\ref{sec:related}.

\subsection{What the standard framing cannot capture}
Putting the three observations together: each party has a family
$\mathcal{F}_A,\mathcal{F}_B$ of candidate functions; each family
carries a partial-order ranking; both family and ranking depend on
the counterparty. Choosing which $f \in \mathcal{F}_A \cap
\mathcal{F}_B$ to actually compute is itself a privacy-sensitive
computation, because the choice reveals information about each
party's family and ranking. The
standard framing assumes this choice has already been made out of
band, and so has nothing to say about its privacy.

\section{Why PSI Is Not the Answer}
\label{sec:psi}
A reader familiar with the cryptographic toolkit will at this point
suggest Private Set Intersection (PSI). PSI~\cite{psi-classic}
allows two parties holding sets $S_A,S_B$ to learn $S_A \cap S_B$
and nothing more. Substituting willingness families for arbitrary
sets seems to do the job: each party submits $\mathcal{F}_A$ and
$\mathcal{F}_B$, the intersection is the set of mutually acceptable
functions, and the parties pick one. We argue PSI is the wrong
primitive on three counts.

\paragraph{1. PSI returns the wrong object.} PSI gives both parties
the entire intersection $\mathcal{F}_A \cap \mathcal{F}_B$. But one
acceptable function suffices for the parties to proceed; revealing
the rest is unnecessary leakage. PSI is built for the case in which
the intersection is the answer. Here the intersection is the
search space, not the answer.

\paragraph{2. Preferences cannot be encoded directly.}
The standard PSI primitive operates on sets, not on ordered or
weighted sets. Variants that incorporate weighting (threshold PSI,
labeled PSI, and so on) either reveal the weights or require
encoding choices that bind weights to set elements in ways that
themselves leak the ranking. Yet the rankings are sensitive, in
many cases more so than the families themselves
(Section~\ref{sec:apps}).

\paragraph{3. PSI assumes absolute sets.} PSI does not naturally
accommodate sets whose contents depend on the counterparty.
Conceptually one could imagine $A$ computing its family for
counterparty $B$ just-in-time, but the very act of computing it
requires knowing something about $B$, and the relative-preference
problem reappears one level up.

None of this makes PSI a bad primitive. It solves a neighboring
problem. What we need is a \emph{selection} step over a
partially-ordered, counterparty-dependent family.

\section{Negotiation Inside the Security Model}
\label{sec:fpmpc}

\begin{figure*}[t]
\centering
\includegraphics{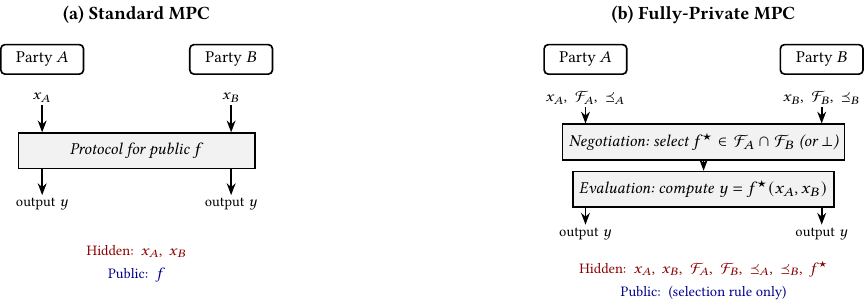}
\Description{Two block diagrams side by side. On the left, standard
MPC: parties A and B send their private inputs to a protocol for a
public function f, and both receive the output y. On the right,
Fully-Private MPC: each party sends its input, its family of
acceptable functions and its preference order to a negotiation step
that secretly selects a function, followed by an evaluation step
that returns only the output y to both parties.}
\caption{Standard MPC versus Fully-Private MPC. Standard MPC takes
a publicly agreed function $f$ and hides only the parties' inputs.
\textsc{fpmpc} treats each party's willingness family $\mathcal{F}_i$ and
preference order $\preceq_i$ as additional private inputs, runs a
negotiation phase that selects a function $f^\star$ from
$\mathcal{F}_A \cap \mathcal{F}_B$ (or outputs $\bot$ on empty
intersection), and produces only $y = f^\star(x_A,x_B)$. Neither
party receives $f^\star$ from the protocol; the residual leakage of
$f^\star$ implied by $y$ is treated in Section~\ref{sec:fpmpc-limits}.}
\label{fig:overview}
\end{figure*}

We now propose the reframing positively. Call the missing step the
\emph{negotiation step} and let us be precise about what we want
from it. Figure~\ref{fig:overview} previews the contrast
between standard MPC and \textsc{fpmpc} that this section develops.

\subsection{The setting}
Two parties $A$ and $B$ (the $P_1$ and $P_2$ of Section~\ref{sec:intro})
hold private inputs $x_A,x_B$. Each holds a private willingness
family
\[
\mathcal{F}_A = \{f_i(x_A,\cdot) : i \in I_A\}, \quad
\mathcal{F}_B = \{f_j(\cdot,x_B) : j \in I_B\},
\]
where each $f_i,f_j$ is a partial function: it may be undefined on
some inputs, as ``earliest common time'' is when the parties have no
time in common.\footnote{Partial functions, not total functions, are
the right object. Real computations have undefined cases, and
\textsc{fpmpc} needs refusal and unacceptable outputs to be
first-class parts of the functionality, not folded into
preprocessing.} Each
family carries a partial order $\preceq_A,\preceq_B$ encoding the
party's preferences.\footnote{We assume each party can articulate a
partial order on its family. Real preferences may be inconsistent,
only partially formed, or costly to elicit; we treat elicitation as
a separate problem, and \emph{truthful} submission as an open one
(Section~\ref{sec:open}).} Throughout we write $f \prec_A f'$ to mean
that $A$ prefers $f'$ to $f$ (so the more preferred element is on
the right).

\paragraph{Threat model.}
We state the threat model explicitly, as was asked at the workshop,
because it is not the standard one. What is protected is
each party's input $x_i$, its family $\mathcal{F}_i$, its ranking
$\preceq_i$, and the selected function. The adversary is the
negotiating counterparty: the party one must cooperate with to get
any output at all is the party one hides the family and its ranking
from. Collaborator and adversary are the same party, which is why
the standard MPC adversary taxonomy sits awkwardly on the
negotiation step. Outsiders are adversaries as well
(Section~\ref{sec:def}). We take the adversary to be passive (curious),
and the selection rule and the protocol to be public. Three
behaviors fall outside this model, and we come back to each:
deviating from the protocol (Section~\ref{sec:MPC-techniques}), submitting
a family or ranking that misrepresents one's willingness, and
probing the counterparty over repeated runs
(Section~\ref{sec:fpmpc-limits}).

\paragraph{The counterparty parameter, made explicit.}
We have written $\mathcal{F}_A$ and $\preceq_A$ as if they were
independent of the counterparty. Section~\ref{sec:relative} argued, and
Section~\ref{sec:apps-ti} will reinforce, that they are not. What
matters about the counterparty is either its identity
$\mathrm{id}(B)$, when $A$'s ranking depends on who $B$ is, or its
role $\mathrm{role}(B)$, when it depends on $B$'s class (peer,
competitor, regulator, insurer, \ldots). Writing $B$ for either,
the willingness family is then properly
\[
\mathcal{F}_A^{B} = \{f_i(x_A,\cdot) : i \in I_A^B\}, \quad
\preceq_A^{B},
\]
and symmetrically for $B$. Section~\ref{sec:apps-genomic} requires
$\mathcal{F}_A^{B}$ to be $B$-indexed in a strong sense, since some
functions are absent from it for some $B$ at any price;
Section~\ref{sec:apps-ti} requires only role-indexing, which presupposes a
way to establish role membership without revealing identity
(out of scope here). Protecting the indexing parameter itself is a
question we
return to in Section~\ref{sec:open}. We usually omit the superscript when
it is clear from context.

\subsection{The negotiation functionality}
\label{sec:negotiate}
The ideal negotiation functionality $\mathsf{Negotiate}$ takes
$(\mathcal{F}_A,\preceq_A,x_A)$ from $A$ and
$(\mathcal{F}_B,\preceq_B,x_B)$ from $B$, and proceeds as follows:
\begin{enumerate}
\item Form the joint compatibility set $\mathcal{F}_{AB} =
  \mathcal{F}_A \cap \mathcal{F}_B$ (in a sense to be made
  precise\footnote{When are $f_i \in \mathcal{F}_A$ and $f_j \in
  \mathcal{F}_B$ ``the same''? Syntactically identical, semantically
  equivalent on the joint inputs, or something intermediate? We
  leave the right notion of equivalence open.}: candidate functions
  agreed upon up to identification).
\item If $\mathcal{F}_{AB} = \emptyset$, output a designated symbol
  $\bot$ to both parties and halt.
\item Otherwise, select a function $f^\star \in \mathcal{F}_{AB}$
  according to a published joint selection rule
  (Section~\ref{sec:tech-secret-f} gives one; another is a Pareto-optimal
  element under $\preceq_A,\preceq_B$ with ties broken by joint
  randomness).
\item Compute $y = f^\star(x_A,x_B)$, with $y = \bot$ when $f^\star$
  is undefined for this input (Section~\ref{sec:tech-part}), and deliver $y$
  to both parties.
\end{enumerate}
The critical property we ask of $\mathsf{Negotiate}$ is that the
protocol transcript reveal no information about $f^\star$, the
counterparty's willingness family, or the counterparty's preference
order beyond what is implied by the party's own state, the public
selection rule, and the delivered output $y$. The protocol may
not be able to hide $f^\star$ from $y$ alone (the output is
informative about which function was applied), but it must not
contribute leakage beyond that. We make this precise in
Section~\ref{sec:fpmpc-limits}. The selection rule is public, as the
protocol is. How two parties come to agree on it was asked at the
workshop, and we answer in Section~\ref{sec:tech-secret-f}.

\subsection{A concrete instance}
\label{sec:fpmpc-instance}
To anchor the definition, consider a small calendar negotiation
in which both parties' willingness families contain two functions:
$f_{\textrm{first}}$, which returns the earliest time at which both
parties are available, and $f_{\textrm{rand}\cap}$, which returns a
uniformly random element of the intersection of their availabilities
(with both parties contributing randomness). Both functions output a
single time slot, of the same type.

Party $A$ ranks $f_{\textrm{first}} \prec_A^B f_{\textrm{rand}\cap}$:
$A$ prefers randomization because it does not reveal that the
chosen time is the earliest available. Party $B$ ranks the
reverse, $f_{\textrm{rand}\cap} \prec_B^A f_{\textrm{first}}$,
preferring the deterministic choice. Both elements of
$\mathcal{F}_{AB} = \{f_{\textrm{first}}, f_{\textrm{rand}\cap}\}$
are Pareto-optimal under $(\preceq_A^B, \preceq_B^A)$. Under the
rule of Section~\ref{sec:tech-secret-f} a random choice decides whose
ranking comes first, so $f^\star$ is $A$'s first choice or $B$'s
first choice, each with probability one half. The protocol outputs
$y = f^\star(x_A,x_B)$, a single time.

Neither $A$ nor $B$ is told which function produced $y$, and $y$
alone does not settle it. A party knows its own calendar but not
the other's. If $y$ is its own earliest free time, both functions
can have returned it. If it is not, the party cannot tell whether
$y$ is the earliest time at which both are free. This protects the
inputs as well. A party that knew
$f^\star = f_{\textrm{first}}$ would learn that the other is busy at
every earlier time at which it is itself free. Not knowing
$f^\star$, it cannot conclude this. Section~\ref{sec:leakage} works the
example out, including the cases in which the ambiguity fails. The
example also illustrates a constraint on $\mathcal{F}_{AB}$: hiding
$f^\star$ requires the functions in $\mathcal{F}_{AB}$ to be
\emph{observationally equivalent} under each party's state and
prior. If, given what a party knows, an output can have come from
only one function in its family, a single execution reveals
which $f^\star$ was selected (Section~\ref{sec:fpmpc-limits}). A
poorly chosen
$\mathcal{F}_{AB}$ leaks $f^\star$ trivially, for instance through
the output's type.

\subsection{Fully-Private MPC (\textsc{fpmpc})}
\label{sec:fpmpc-def}
We call any cryptographic protocol that realizes (an appropriately
relaxed version of) $\mathsf{Negotiate}$ a \emph{Fully-Private
Multi-Party Computation} (\textsc{fpmpc}) protocol. The label is meant to
mark the additional ``layer'' of privacy: standard MPC hides
$x_A,x_B$ given $f$; \textsc{fpmpc} additionally hides the families,
the rankings, and the selected $f^\star$.

\paragraph{On the name.} ``Fully'' marks scope, not strength. The
previously external layer (the families, the rankings, and the
selection) is brought inside the security model; that is all the
word claims. It is not a claim of zero leakage: the exact guarantee
is bounded in Section~\ref{sec:fpmpc-limits}, and it is the ordinary
simulation guarantee applied one level up.

\paragraph{Security definition (passive adversary).}
Following the simulation-based convention~\cite{lindell-simulation},
let $\theta_A = (\mathcal{F}_A,\preceq_A,x_A)$ denote $A$'s private
state and $\theta_B$ symmetrically. Let $\Pi$ be a two-party
protocol intended to realize $\mathsf{Negotiate}$, let
$\mathrm{view}_B^\Pi(\theta_A,\theta_B)$ denote $B$'s view in a real
execution of $\Pi$, and let $y$ denote the protocol output. We say
$\Pi$ is \emph{secure against a passive $B$} if there exists a
probabilistic polynomial-time simulator $\mathcal{S}_B$ such that
for all $\theta_A,\theta_B$
\[
\{\mathcal{S}_B(\theta_B, y)\} \approx_c
\{\mathrm{view}_B^\Pi(\theta_A,\theta_B)\},
\]
where $\approx_c$ denotes computational indistinguishability. This
is the conditionally secure version; in the unconditional one the
two distributions are required to be identical, which in the general
case needs a third party to take part
(Section~\ref{sec:mediation}). The analogous
condition defines security against a passive $A$. The substantive
content of the
definition is in what $\mathcal{S}_B$ does \emph{not} receive as
input: not $\theta_A$, and not $f^\star$. A protocol satisfying this
is what we mean by an \textsc{fpmpc} protocol.

\paragraph{Why passive first.} The passive model focuses on privacy
violations by parties who follow the protocol as written, and it is
sufficient for studying the negotiation layer itself; the
foundational MPC results were likewise obtained passive-first, with
the active model developed afterwards. Since $\mathsf{Negotiate}$
is a (randomized) function of the inputs $\theta_A,\theta_B$, the
standard techniques against active adversaries surveyed in
Section~\ref{sec:MPC-techniques} apply to it as to any other function. We
are explicit about what they do not settle. The headline
applications of Section~\ref{sec:apps} are strategic. A party that follows
the protocol to the letter can still submit a family or a ranking
that misrepresents its willingness, and it can run the negotiation
again with crafted families to probe the counterparty. Neither is a
deviation from the protocol, so security against active adversaries
catches neither. These are problems 2 and 3 of Section~\ref{sec:open}.

\paragraph{Standard MPC as a degenerate case.}
When $\mathcal{F}_A^B = \mathcal{F}_B^A = \{f\}$,
$\mathsf{Negotiate}$ degenerates: $f^\star = f$, the negotiation
phase has no work to do, and the protocol reduces to standard MPC
evaluation of the agreed $f$. Standard MPC is the corner of
\textsc{fpmpc} where both willingness families are the same
singleton.

\paragraph{Isn't selection just another input?} A natural
objection runs: encode the willingness families and rankings as
inputs to one agreed universal function that performs the selection
internally, and standard MPC applies. We agree, and that is
the point. Such an encoding is the generic realization of
$\mathsf{Negotiate}$, described in Section~\ref{sec:tech-secret-f}, not a
refutation of it; what the literature has not supplied is the
specification of
the encompassing functionality, what it must compute and what it
must hide, and that specification is this section. The
input-restriction variant, ``only enter the data you are willing to
share,'' fails for a different reason: which inputs a party
withholds is itself informative, the function rather than the input
filter determines what the output reveals, and willingness is
counterparty-indexed, so the data one is willing to share is not a
fixed set.

\paragraph{Unwillingness becomes passive.} The parties of
Section~\ref{sec:apps} may be strategic or simply unwilling: a party may
prefer that no function be computed at all. In classical MPC, which
assumes,
sometimes silently, that the parties are willing to execute the
agreed $f$, an unwilling party has one recourse: halt the protocol.
Halting is a deviation, an \emph{active} attack. Here an unwilling
party can submit a family that reflects its unwillingness, up to and
including a family whose intersection with the counterparty's is
empty, and follow the protocol to the $\bot$ output. The strategy
complies with the protocol, hence it is \emph{passive}. This is
not an accident: refusal is part of the functionality, through the
partial functions and the $\bot$ output of
Section~\ref{sec:negotiate}. Nor does a function arrive as the other side's
proposal, to be rejected for that reason: the families are submitted
privately, and the selected function is not attributed to either
party. The question of interest is then no longer
whether a party may decline, which it may, but what it means to
submit a family that misrepresents a willingness the party actually
has (Section~\ref{sec:open}).

\paragraph{Is this the missing primitive?} The question was put at
the workshop, since we construct no new primitive. We do not claim
that \textsc{fpmpc} is a single, settled primitive. What we supply is the
specification of the functionality, a first definition of its
security, and a generic way to realize it with existing MPC
(Section~\ref{sec:tech-secret-f}). Dedicated primitives that handle a
family of functions more efficiently than the generic route are open
(Section~\ref{sec:open}).

\subsection{Output structure: leak-by-design}
\label{sec:fpmpc-output}
The choice of what $\mathsf{Negotiate}$ outputs is itself a design
parameter. Returning
``a time'' versus returning ``a time, possibly inconvenient''
versus returning ``no satisfactory time'' encode different choices
about what to reveal of the willingness families via the output.
The same holds for $\bot$: an empty intersection and an input for
which $f^\star$ is undefined can share one symbol or have two.
$\mathsf{Negotiate}$ should be parametric in this choice. The
protocol designer has to choose, with the parties' consent, what the
output discloses.

\subsection{What \textsc{fpmpc} can and cannot hide}
\label{sec:fpmpc-limits}
The reframing carries a caveat that we make explicit. \textsc{fpmpc}
distinguishes two sources
of leakage about $f^\star$, the counterparty's willingness family,
and the counterparty's preferences:
\begin{enumerate}
\item \emph{Transcript leakage}: information conveyed by the
protocol messages exchanged during negotiation and evaluation,
beyond what the eventual output $y$ implies.
\item \emph{Output leakage}: information conveyed by $y$ itself,
given the parties' priors and own states.
\end{enumerate}
\textsc{fpmpc} is a statement about (1). The simulation-based definition
above asks that the protocol view be simulatable from $(\theta_i, y)$;
that is exactly the requirement that the transcript add nothing
beyond $y$. \textsc{fpmpc} makes no claim about (2), which is
functionality-induced and unavoidable in any protocol that delivers
a meaningful output. This is standard in the MPC literature: the
simulation-based framework~\cite{lindell-simulation} gives the
simulator the output of the functionality for this reason.

\paragraph{Observation (output-induced leakage is unavoidable).}
For any protocol $\Pi$ realizing $\mathsf{Negotiate}$, if for party
$A$ and observed output $y$ there is exactly one $f$ in $A$'s own
family $\mathcal{F}_A$ such that $f(x_A, x_B) = y$ is consistent
with $A$'s state, then $A$ necessarily learns $f^\star = f$. No protocol can hide $f^\star$
beyond the observational equivalence class induced by $A$'s state
and $y$.

The framework thus locates the unavoidable leakage where it arises,
in the structure of the families and the choice of output
structure, rather than blaming the protocol designer for something
no protocol can prevent. It is also the place to intervene:
reducing the leakage budget is a design choice, not a property to be
extracted from clever cryptography.

\paragraph{Inference Control.} One way to intervene is old. In
computer security, Inference Control was studied in the 1970s,
before the definition of MPC~\cite{Denning82}. Two solutions were
proposed for the case in which the software detects, during a
computation, that the leak is unacceptable: the computation halts,
or it gives an incorrect answer. The second is unacceptable in an
MPC context. The first can be done here: besides $f^\star$ the parties
compute, using MPC, a security check function $g$ on their joint
input, and the output is $\bot$ when $g$ finds this input to be a
security risk. For calendars, $g$ can be True when the two parties
have too many free times in common, which neither can know
beforehand. We do not develop this here; it deserves a treatment of
its own.

\paragraph{What is out of scope.} Two further matters are not
addressed by the definition above and we flag them explicitly. \emph{Strategic submission}: a rational party may
choose to misrepresent its willingness family or preference order to
$\mathsf{Negotiate}$ to gain advantage; the truthfulness of the
private inputs is a mechanism-design question that no adversary
model of MPC covers. \emph{Repetition}: a counterparty that engages
in repeated $\mathsf{Negotiate}$ invocations can vary contexts
adaptively to probe the shape of $\mathcal{F}_A^B$ and
$\preceq_A^B$. A related question from the workshop was whether a
party that changes its own ranking generates leakage. It can: a
different ranking may select a different function and give a
different $y$, and a counterparty who sees both outputs can compare
them. The original definition of MPC already accepts that the
output leaks something; specifying what is acceptable has its
subtleties. Both items are open problems (Section~\ref{sec:open}).

\subsection{Pre-negotiation and the table-shape problem}
\label{sec:pre-negotiation}
We have described \textsc{fpmpc} as a two-stage protocol: negotiation
then evaluation. Real deployments often have a prior third stage.
Before parties can negotiate over their willingness families they
may need to agree on the framework of negotiation itself: what
counts as ``the same'' function (the equivalence question flagged
in Section~\ref{sec:negotiate}), what selection rule applies, what level of
counterparty indexing is in force, and what role attestations are
required. The classic non-cryptographic illustration is the
months-long pre-negotiation over the literal shape of the table at
the 1968 Paris Peace talks between the United States and North
Vietnam: the shape encoded which parties were recognized in the
talks, and that recognition had to be settled before substantive
negotiation could begin.

Where roles are well understood and the framework can be fixed in
advance (the calendar of Section~\ref{sec:calendar}; the smart home of
Section~\ref{sec:apps-iot}), this stage collapses to a deployment-time
configuration and need not appear in the protocol at all. In
adversarial areas (Section~\ref{sec:apps-vuln}, Section~\ref{sec:apps-ti},
Section~\ref{sec:apps-agents}) it does not collapse: the
pre-negotiation is itself a privacy-sensitive interaction whose
leakage should be modeled in the same vocabulary as the
negotiation it precedes, and the right treatment is plausibly
recursive.

\section{Technical Details}
\label{sec:tech}
We survey current techniques and explain how we adapt them to our
needs.

\subsection{Current MPC techniques}
\label{sec:MPC-techniques}
The work on secure multi-party computation is so extensive that, due
to space limitations, we can only do a very high level survey.

First of all, the techniques are very different whether conditional
or unconditional security is used. The complexity of
the solution increases dramatically when security against dishonest
insiders is required.

\emph{We first assume that adversarial parties are only curious.}
The \emph{conditional security} scenario is only meaningful if party
$P_i$ knows the public key of all other parties $P_j$ and parties
$P_j$ have given out their public key in a \emph{consistent
way}~\cite{borcherding1996levels}. If the number of parties is two,
one can use Yao's \emph{oblivious circuit
evaluation}~\cite{Yao86}.\footnote{See also
\url{https://en.wikipedia.org/wiki/Garbled_circuit}.} Yao's
oblivious circuit evaluation technique has been generalized to more
parties, e.g., in~\cite{GMW87} (see
also~\cite{GoldreichMicaliWigderson91}).

In the \emph{unconditionally secure} scenario, we use secure
channels between any two parties. (This requirement was relaxed
in~\cite{DolevDworkWaartsYung93} and follow-up work.) Let us start
by considering the two-party case. It is well known that the
Boolean AND function will leak. Kushilevitz~\cite{Kushilevitz92}
characterized which functions can and cannot be computed privately,
and proposed a protocol for those that can. When having
$n\geq 2t+1$ parties, where $t$ is a bound on the number of curious
parties, secret sharing is a major building
block~\cite{Blakley79,Shamir79}. In a $(t+1)$-out-of-$n$ perfect
secret sharing scheme, a distributor makes $n$ shares of a secret
$s$ so that $t$ parties have no information\footnote{The joint
distribution of these shares is independent of the distribution of
the secret.} about $s$. However, any $t+1$ parties can recover it.
In the context of MPC, one computes with these shares in such a way
that one obtains shares of the output. These last shares are then
made public, and from any $t+1$ of these shares of the output, the
actual output can be computed. For more details, consult
e.g.,~\cite{BGW88,CCD88}, and~\cite{CramerDamgardMaurer00} for a
generalization.

To better understand the complexity when dealing with \emph{active
insiders}, note that parties can halt, as observed by
Cleve~\cite{Cleve86}. In the case of a two-party protocol, the only
solution is to increase the number of parties to $n\geq 2t+1$ in the
conditionally secure case and to $n\geq 3t+1$ in the unconditionally
secure case, where $t$ is a bound on the number of dishonest
parties.

When dealing with \emph{active adversaries} the protocol becomes
much more complex because, when shares are distributed, this could
be done in an inconsistent way, i.e., some points not being on the
polynomial they should be on. The main technique to deal with this
is to replace secret sharing with \emph{Verifiable Secret Sharing}
(see e.g.,~\cite{CGMA85,BGW88,CramerDamgardMaurer00}). In the
\emph{conditionally secure} scenario the concept of zero-knowledge
interactive proof can be used,
see~\cite{GoldreichMicaliWigderson91}.

At the workshop it was asked whether the parties need a secure
channel to negotiate the function. It depends on which model is
used. Unconditional security assumes secure channels, as said
above. In the conditional scenario, parties who know each other's
public keys can set one up, and so can parties who share only a weak
secret such as a password~\cite{christianson-weak-secrets}.

\subsection{How to adapt MPC for partial functions}
\label{sec:tech-part}
We now explain how to adapt MPC to work with partial functions. If
$Y$ is the range of the function, we consider the superset
$Y'=Y\cup \{\bot\}$, assuming $\bot\notin Y$. The parties
compute $\bot$ when $f$ is unspecified for their input
$(x_1,\ldots,x_n)$. Standard techniques for MPC can
then be used. Note that $\bot$
is then an output like any other. It tells the parties that the
function is not defined for their joint input, and they may conclude
from this whatever logically follows.

\subsection{How to select a function and keep it secret}
\label{sec:tech-secret-f}
In Section~\ref{sec:fpmpc} we explained how each party can rank its
preferences using a partial ordering $\preceq$. We now explain how
to implement this using MPC. For simplicity we assume we have only
two parties.

Let us first ask how, given these two preference rankings, a final
ranking can be made. Let $f_{j_1}, f_{j_2},\ldots$ be the functions
that both are willing to execute, i.e., the set $\mathcal{F}_{AB}$
of Section~\ref{sec:negotiate}. To each of these corresponds a
pair of preferences, one of $A$ and one of $B$. A standard approach
is the use of the lexicographical order~\cite{Rosen19}, which works
in the same way as ordering words in a dictionary. If the
lexicographical order is used, the highest preference of $A$ is
chosen, except when $A$ has several that it prefers equally or
cannot compare. Only in that case does $B$'s choice have an impact.
A tie that remains after both rankings have been used is broken at
random.
In the case of the colexicographical order, the roles of $A$ and $B$
are reversed.

These approaches are meaningful if $A$ and $B$ are part of some
hierarchy, in which case it is easy for them to decide which of the
two is used. Otherwise, MPC should randomly\footnote{The random
bits come from the random tapes of the parties
(Section~\ref{sec:def}).} select whether the lexicographical or the
colexicographical
order is used. Note that this is different from choosing a random
function $f_{j}$. Indeed, in that case neither $A$ nor $B$ may like
it.

Adapting MPC to deal with the above is easy. Instead of regarding
the input of party $P_i$ as $x_i$, we regard the input as in
Section~\ref{sec:fpmpc}, i.e., $(\mathcal{F}_i,\preceq_i,x_i)$.

The selection, the evaluation of the selected function, and the
output $\bot$ where needed then form one (randomized) function of
these inputs.
A protocol for it gives the families and the rankings the protection
that the MPC technique used gives to ordinary inputs: conditional or
unconditional, and against passive or active adversaries, under the
conditions surveyed in Section~\ref{sec:MPC-techniques}. We prove nothing
beyond
this, and we do not claim that the construction is efficient
(Section~\ref{sec:open}).

How do the parties agree on the selection rule, which is public?
The random choice between the two orders treats both parties alike,
so it can serve as a default that needs no negotiation. Parties who
want another rule have to agree on it first, which is a
pre-negotiation in the sense of Section~\ref{sec:pre-negotiation}. A
participant asked whether the negotiation of algorithms in a TLS
handshake could be done in this way. It could, if the parties
accept not knowing which algorithm is ultimately selected and used.

\subsection{Can we replace mediation?}
\label{sec:mediation}
During the workshop some participants wondered whether one can
replace mediation using our approach. Mediation is used today, for
instance, in real estate and inheritance disputes. First, if we use
an unconditionally secure approach, then, in the
general case, we need a third party to perform MPC, assuming one
passive adversary. This third party might be a (cloud) computer.
Second, if the task of the mediation can be performed by a computer
program, then our approach can be used. Note however that if this
program is complex, MPC might be slow.

The role of the trusted mediator changes accordingly. A mediator
today holds the sensitive data of both sides, and can over- or
under-share. A third party that takes part in the MPC computes on
shares (Section~\ref{sec:MPC-techniques}) and holds no such data. The
second point also bounds what can be captured,
another question from the workshop. A negotiation in which offers
are explained, revised, or invented at the table is more than the
evaluation of a program fixed in advance. Only the part of it that
is such a program is captured.

For the two examples named above, that part has the following form.
In the sale of a property, the inputs are the lowest price the
seller would accept and the highest price the buyer would pay,
together with conditions such as the date of handover. The family
may contain a function that only says whether a price acceptable to
both exists, and one that returns such a price, for instance the
midpoint. In an inheritance dispute, the input of each heir is
which items of the estate it wants and what they are worth to it.
The family holds the ways of dividing the estate that the heir is
willing to have applied, for instance to sell everything and split
the proceeds, or to let each heir keep the items it values most and
settle the difference in money.

\section{The Pattern Beyond Calendars}
\label{sec:apps}
We now indicate why we believe the structure (willingness
families, partial-order preferences, pair-relative rankings,
negotiation as selection) is widespread. In each example $P_i$ is
the party whose willingness we describe (the $A$ of
Section~\ref{sec:fpmpc}) and $P_j$ is the counterparty. Each example
highlights an aspect of the framework that the calendar case either
does not isolate or does not stress-test. We do not claim
depth in any of these sketches; we claim that once the pattern is
named, it appears in domains the MPC literature has so far treated
as unrelated. It also extends beyond information goods: two
co-owners of an apartment or a car each have a family of acceptable
allocations, and an allocation leaked through one candidate
function, such as a public listing of availability, lets others
infer when the property is vacant.

\subsection{Two regimes of function selection}
\label{sec:regimes}
The reframing must be scoped, and we scope it here. In the
deployments where MPC runs today, the choice of $f$ is settled by
months of cooperative, out-of-band governance: schemas, input
validation, legal terms, and the function along with them. The
Danish sugar-beet auction~\cite{bogetoft-sugarbeet}, the Boston
gender pay-gap studies~\cite{boston-paygap}, and the Estonian
tax-and-education study on Sharemind~\cite{sharemind-taxes} all
have this shape. By protocol time the willingness families are
effectively singletons, and \textsc{fpmpc} degenerates to standard MPC
exactly as Section~\ref{sec:fpmpc-def} describes. Nothing is wrong in this
regime, and nothing needs fixing.

The second regime is the one this paper targets: interactions in
which the willingness ordering (the family and the ranking on it)
has strategic value to the counterparty, so that the selection step
is the sensitive step.
Private selection is warranted when disclosure of the willingness
ordering hands the counterparty
exploitable advantage; otherwise out-of-band selection is cheap and
correct, and we do not claim \textsc{fpmpc} for it.

The deployment map supports this reading. MPC's
deployments sit where selection could be settled cooperatively, and
MPC has long been absent everywhere else; Smart's EUROCRYPT 2017
invited talk assessed that MPC lacked key
applications~\cite{smart-eurocrypt}, and the 2024 picture of
deployments that grew but were each built to order~\cite{smart-queue}
is the same split seen later: growth where selection is cooperative,
a gap where it is not. The gap is what a missing selection step
predicts. The sketches that follow all sit in the
adversarial-selection regime; that is why they were chosen. The
parties in them are also strategic: they have reasons to
misrepresent their willingness, which the definition of
Section~\ref{sec:fpmpc-def} does not address (problems 2 and 3 of
Section~\ref{sec:open}).

\subsection{Coordinated vulnerability disclosure}
\label{sec:apps-vuln}
$P_i$ is a security researcher who has discovered a vulnerability;
$P_j$ ranges across a large public technology vendor, a
venture-backed startup, an industrial control-system (ICS)
manufacturer,
the operator of a foreign-owned piece of critical infrastructure,
and an open-source maintainer. The researcher holds a severity assessment, the maturity of the
exploit, and a minimum acceptable timeline below which they will
not agree; the vendor holds its deployment exposure, its patch
readiness, and its coordination constraints across affected
parties. The function family is the set of rules mapping these
inputs to a disclosure timeline and embargo schedule: fixed-offset
rules (30, 60, 90, 180 days), exposure-weighted rules that lengthen
with the vendor's install base, readiness-gated rules that release
on patch availability under a hard cap, and multi-vendor rules that
synchronize embargoes. Each rule is one $f$; the family is the
menu. Terms such as public credit, bounty structure, CVE timing,
and conference briefing rights are contract clauses rather than
functions of the private inputs; they travel with the negotiation
but sit outside the formalism, and we mark them as such.

The pair-relative effect dominates here. A researcher's ranking for
a large vendor with a mature response team inverts the ranking for
an open-source maintainer with no security staff: shorter timelines
and public credit are preferred in the first case, longer timelines
and quiet coordination in the second. For
an ICS or critical-infrastructure operator the ranking shifts
again, toward extended embargo and multi-vendor coordination. A
single ``responsible disclosure policy'' is one $f$ in a much
larger family.

The argumentative point this example makes that calendar does not:
preference leakage has \emph{operational dollar cost}. A vendor
who learns the researcher's fallback timeline has every reason to
stall to exactly that fallback. Concealing the willingness ordering
is leverage.

\paragraph{Current practice and the coordinator.} Today the two
sides either exchange their positions directly, which is the leak
just described, or go through a coordinator. The EU's NIS2 directive has
each member state designate a computer security incident response
team (CSIRT) that acts as ``trusted intermediary''
between the reporter and the manufacturer, with negotiating
disclosure timelines among its tasks.\footnote{Directive (EU)
2022/2555, Article 12(1).} The negotiation then has three parties,
as was pointed out at the workshop. The coordinator is a mediator
in the sense of Section~\ref{sec:mediation}: it holds the report, hears the
constraints of both sides, and can pass on too much or too little.
In the unconditionally secure setting a third party is needed in any
case. A coordinator in that role would help to compute the timeline
while holding none of this. Such negotiations are also likely to be
iterated, for instance when a patch slips. What repetition does to
the guarantees is open (Section~\ref{sec:open}, problem 2).

\subsection{Threat-intelligence and incident-data sharing}
\label{sec:apps-ti}
$P_i$ is a corporate security operations center (SOC) and $P_j$
ranges across an ISAC peer (cooperative), a direct competitor
(adversarial), a national CERT (authoritative), a cyber-insurance
carrier (commercial), and a security vendor offering aggregation
(extractive). The function family is rich: indicator-of-compromise
matching, attack-pattern correlation, attribution clustering,
victim-industry overlap statistics, infrastructure-overlap
analysis, joint hunting against shared adversaries~\cite{nist-ti-sharing}.
The private inputs are the parties' indicator sets and incident
records; the functions are joint computations on them: matching is
PSI-shaped, overlap statistics are joint aggregates, correlation
and clustering are joint analyses. Which analysis to run is the
selection. Restricting one's inputs is not a substitute for it
(Section~\ref{sec:fpmpc-def}).

The argumentative point: it is the counterparty's \emph{role}
that drives the preference shift, not their individual identity.
Two competitor SOCs are interchangeable as recipients in the
sense that matters here; a competitor and an ISAC peer are not.
This generalizes the relative-preference observation of
Section~\ref{sec:relative}: the relevant parameter on $\preceq_A$ is
$\mathrm{role}(B)$ rather than $B$ itself. Further, \emph{what
$P_i$ would have been willing to share with a different class of
counterparty is itself competitive intelligence}. Leakage of the
willingness ordering tells competitors what $P_i$'s defensive
capability could yield to them under more favorable framings.

\paragraph{Current practice.} The selection is settled in advance by
written sharing rules: the types of information that may be shared,
the conditions, the approved recipients, and a handling label such
as the Traffic Light Protocol~\cite{nist-ti-sharing}. The rules
give one fixed menu per class of recipient, and applying them is
visible: what arrives, and what does not, shows a recipient how it
has been classified. The same guide lists exposure of the
organization's protective or detective capabilities among the
challenges of sharing.

\subsection{Compensation and contract negotiation}
\label{sec:apps-comp}
$P_i$ is a candidate; $P_j$ ranges across a large public technology
company, an early-stage startup, an academic institution, a
government laboratory, a non-profit, and a consulting firm. A
package has many terms: base salary, signing bonus, equity with
cliff and refresh, bonus formula, remote-work rights, severance.
The private inputs are the candidate's reservation values and
constraints on one side and the employer's band, budget, and
internal-equity constraints on the other. The function family is
the set of package-structure computations over them: match or
no-match at a given structure, midpoint rules on overlapping ranges,
structure swaps that trade base against equity at fixed cost to the
employer. The wage is one output of one member of the family, not
the function.

The argumentative point is one of scale. A whole industry of
negotiation coaching exists because preference privacy in this
setting is monetizable: ``never name your number first'' is folk
wisdom for the proposition that revealing the willingness ordering
hands $P_j$ negotiating surplus. That this advice has a price tag
is evidence that \textsc{fpmpc}-style guarantees would be valued.

\subsection{Personal IoT and smart-home telemetry}
\label{sec:apps-iot}
$P_i$ is a smart-home owner and $P_j$ ranges across the device
manufacturer, the cloud service backing the device, the local
electricity utility, a household insurer, a law-enforcement
subpoena, an advertiser, an academic researcher under an
institutional review board (IRB), and a
family member with shared-household access. The function family
is concrete: raw telemetry, daily or weekly aggregates,
event-level data with cryptographic deletion guarantees,
on-device computation with output-only sharing,
differential-privacy-bounded statistics, federated-learning
gradient contributions, and conditional alerts for specific
events only.

The argumentative point is the deployment diagnosis: \emph{current
commercial practice is the single-$f$ failure mode}. A typical
smart-home product offers a
coarse single-toggle consent (``share data: on/off''), with the
function effectively fixed by the vendor's privacy policy. The
householder's willingness family is much richer than the toggle
admits, and the variation across the eight listed counterparty
types is qualitative rather than quantitative. The consent menu is
itself sensitive: a householder's per-counterparty willingness
reveals what they expect from each relationship, so its disclosure
is a cost before any data flows. Smart-meter
aggregation~\cite{smartmeter} is one case: the utility wants one
statistic, the consumer would consent to a different one.
Cryptographic work on
privacy-preserving aggregation in this
setting~\cite{kursawe-danezis-kohlweiss} addresses one fixed
choice of statistic; \textsc{fpmpc} addresses the prior question of
which statistic is selected.

\subsection{Genomic and health-record sharing}
\label{sec:apps-genomic}
$P_i$ is an individual with a sequenced genome or accessible
electronic health records, and $P_j$ ranges across an IRB-supervised
academic researcher, a relative seeking family-history information,
a direct-to-consumer ancestry service, a pharmaceutical sponsor, a
public-health agency during an outbreak, an insurer (in
jurisdictions where this is legal), and a forensic
investigator~\cite{erlich-narayanan}. The function family includes
specific variant lookups, polygenic risk-score computations,
ancestry-marker statistics, full-sequence access, relative
matching, aggregated cohort statistics, and federated
model-training contributions.

This is the strongest case of pair-relative: \emph{the function
family itself changes with the counterparty}, not merely the ranking
on it. With an
IRB-supervised cohort study, polygenic risk-score computation is
in $\mathcal{F}_A^B$. With an insurer in many jurisdictions it is
not in $\mathcal{F}_A^B$ at all, regardless of price or terms.
Relative-matching is in $\mathcal{F}_A^B$ for a family member and
absent from it for an advertiser. In the vocabulary of contextual
integrity the case is near-canonical: the same flow is appropriate
in one actor-context pair and a violation in
another~\cite{nissenbaum10}. Modeling this case requires the
family $\mathcal{F}_A^B$ itself to depend on $B$; a $B$-indexed
ranking $\preceq_A^B$ over a fixed $\mathcal{F}_A$ does not suffice.

\subsection{Agent-to-agent negotiation in the AI ecosystem}
\label{sec:apps-agents}
$P_i$ is an individual's personal AI agent acting on its
principal's behalf; $P_j$ is another individual's personal agent,
a service provider's agent (booking, purchasing, contracting,
content licensing), or a platform's agent. The function family
includes almost any joint action an agent can commit its principal
to.

The argumentative point this example makes is forward-looking: in
agent-to-agent interaction, \emph{the function family is not fixed
in advance; it is constructed during the interaction itself}. Each
side proposes, declines, extends, and refines candidate joint
actions. The ``agreed-$f$ then evaluate'' framing of standard MPC
is ill-typed in this setting: there is no single moment of
agreement, only a negotiation trajectory through families that
themselves depend on what each agent learns about the other during
the interaction. This is also where the limit stated in
Section~\ref{sec:mediation} bites, since a family built during the
interaction is not a program fixed in advance. We expect that
\textsc{fpmpc} or some descendant of it will be the right cryptographic
substrate for agent-mediated interactions in the coming decade.

\section{Toward an Inference-Theoretic Model of Negotiation
  Leakage}
\label{sec:leakage}
We sketch, informally, how the leakage of negotiation might be
treated quantitatively. Inference Control~\cite{Denning82} asks what
an output reveals about the inputs (Section~\ref{sec:fpmpc-limits}). We ask the same of
the families, the rankings, and the selected function. The full
development is future work.

\paragraph{A bookkeeping statement.}
Fix the willingness families $\mathcal{F}_A,\mathcal{F}_B$, the
preference orders, the inputs $x_A,x_B$, and the chosen selection
rule. Let $\theta_A = (\mathcal{F}_A,\preceq_A,x_A)$ and $\theta_B$
denote the parties' private states, $f^\star$ the selected
function, $y$ the protocol output, and $\mathrm{view}_A^\Pi$ the
view of party $A$ in a real execution of an \textsc{fpmpc} protocol
$\Pi$. Writing
$I(\,\cdot\,;\,\cdot\mid\,\cdot\,)$ for conditional mutual
information in the standard information-theoretic
sense~\cite{cover-thomas}, the unconditional \textsc{fpmpc} security
condition for $A$ is
\[
I(\theta_B,\, f^\star;\, \mathrm{view}_A^\Pi \mid \theta_A,\, y) \;=\; 0,
\]
read: given $A$'s own state and the protocol output, $A$'s view
contains no further information about $B$'s state or about the
selected function. The condition for $B$ is symmetric. For
conditional security, equality to zero is replaced by negligibility
against polynomial-time adversaries.

The conditioning on $y$ matters. The output does in general carry
information about $\theta_B$ and about $f^\star$, which no protocol
can avoid (Section~\ref{sec:fpmpc-limits}). The requirement is only
that the protocol leaks no \emph{more} than $y$ already implies.

\paragraph{A worked calculation on the calendar.}
Take the example introduced in Section~\ref{sec:fpmpc-instance}, with
$\mathcal{F}_{AB} = \{f_{\textrm{first}}, f_{\textrm{rand}\cap}\}$,
each selected with probability one half. After the protocol, $A$
knows its own calendar $x_A$ and the output $y$, a single time. It
does not know $x_B$.

Observing $y$ tells $A$ that $y \in x_B$, which is information about
$\theta_B$ implied by $y$. What more $A$ can infer depends on
$f^\star$. Let $E$ be the set of times before $y$ at which $A$ is
free. If $f^\star = f_{\textrm{first}}$, then $B$ is busy at every
time in $E$. If $f^\star = f_{\textrm{rand}\cap}$, nothing follows
about $E$. Since $A$ is not told $f^\star$, it cannot draw the first
conclusion: the same output reveals less about $x_B$ when the
function that produced it is hidden. The protection has limits. If
$A$ happens to know that $B$ is free at some time in $E$, then
$f_{\textrm{first}}$ is ruled out and $A$ learns
$f^\star = f_{\textrm{rand}\cap}$. And if $A$ has a prior on $B$'s
calendar, $y$ shifts $A$'s belief about $f^\star$ without settling
it. All these inferences are about what $y$ implies, not about what
the protocol transcript adds.

The example also shows that the leakage budget is not zero in
general. It is whatever the structure of $\mathcal{F}_{AB}$ forces,
and reducing it is a design choice about $\mathcal{F}_{AB}$ and its
output structure (Section~\ref{sec:fpmpc-limits}).

\paragraph{Two design tunables, not one.}
The output structure of $\mathsf{Negotiate}$
(Section~\ref{sec:fpmpc-output}) is one tunable in the design of the
functionality; the \emph{selection rule} is another. Under
the lexicographical rule of Section~\ref{sec:tech-secret-f}, $A$'s
ranking decides and $B$'s is used only where $A$'s leaves a choice,
so the output says more about $\preceq_A^B$ than about
$\preceq_B^A$. The random choice between the two orders spreads this
over both parties. A rule that picks uniformly among the
Pareto-optimal elements, or one that weighs utilities explicitly,
has yet another profile. A complete leakage account must cover
both tunables; whether a single parameter (a leakage budget) can
combine them is open (Section~\ref{sec:open}).

What we present here is a sketch. A formalization will need to (a)
settle the right ambient probability model, (b) specify the
selection rule sufficiently for entropy calculations to be
well-defined, (c) reconcile the mutual-information condition above
with the simulation-based definition of Section~\ref{sec:fpmpc-def} (they
should agree in the unconditional case but the equivalence is not
obvious), and (d) connect with the information-theoretic literature
on secure function evaluation. We leave it to future work.

\section{What Changes if We Accept the Reframing}
\label{sec:discussion}
We indicate what would, in our view, change for the field if
\textsc{fpmpc} (or an analog) were accepted.

\paragraph{The killer-app question becomes well-formed.} Asking
``what is MPC's killer app?'' is, on the reframing, ill-posed rather
than simply unanswered. No single $f$ has emerged as a universal
application because the interactions that would scale, those of the
adversarial-selection regime of Section~\ref{sec:regimes}, do not have
a single $f$ to begin with. They have a family of candidate $f$s
and a selection problem. The question then becomes ``which
willingness-family-and-ranking structure captures this
interaction?'', which is more answerable.

\paragraph{Teaching and adjacent areas.} MPC is typically taught
as: state $f$, build a protocol for $f$. An early lecture on the
fact that $f$ is often not given would help students see when MPC is
the right tool. Secure auctions, federated computation, and
inference-controlled databases likewise take the function as given,
and each could be reread through the \textsc{fpmpc} lens.

\paragraph{Cryptography acquires a research direction.}
An efficient realization of $\mathsf{Negotiate}$ is a serious open
problem: it demands selection under partial-order preferences,
hiding of the selected function, families indexed by counterparty,
and a principled output-structure parameter. The
generic construction of Section~\ref{sec:tech-secret-f} only shows that it
can be realized.

\paragraph{Who adopts? The incentive objection.} Our own evidence
in Section~\ref{sec:apps-comp} cuts both ways. Preference privacy is
monetizable because an information asymmetry exists, and
the party extracting the surplus has no reason to volunteer for a
tool that erases it. ``Never name your number first'' is the
employer's leverage as much as the candidate's defense. Voluntary
adoption by the advantaged side should not be expected.

\paragraph{The mandate answer.} \textsc{fpmpc}'s value is highest where
participation is compelled rather than volunteered, and regulation
supplies the compulsion: pay-transparency
law,\footnote{Directive (EU) 2023/970 (pay transparency);
member-state transposition was due 7 June 2026.} mandatory
reporting of actively exploited vulnerabilities under the Cyber
Resilience Act,\footnote{Regulation (EU) 2024/2847, Article 14,
applying from 11 September 2026.} CSIRT-coordinated disclosure
under NIS2,\footnote{Directive (EU) 2022/2555.} and ISAC
reciprocity expectations. In each, a third party with leverage
compels a fairer outcome against the wishes of whoever profits from
the asymmetry, and \textsc{fpmpc} is the natural infrastructure for
compelled fair negotiation.

Two consequences follow. First, a mandated participant is an
unwilling one.
Unwillingness as such is expressible inside the passive model
(Section~\ref{sec:fpmpc-def}); a mandate that additionally requires
substantive engagement forecloses that route. Determined resistance
then takes two forms. One is deviating from the protocol, for which
the techniques against active adversaries exist
(Section~\ref{sec:MPC-techniques}). The other is submitting families that
misrepresent one's willingness, for which they do not help. The
adoption story and the truthfulness problem are the same gap seen
from two directions (Section~\ref{sec:open}, problem 3). Second, a mandate need not imply an
auditor, though enforcement is easier with one. In the audited
variant, verifiability sits in direct tension with the transcript
adding nothing beyond the output. We do not resolve the tension.
Candidate directions include designated-auditor selective disclosure
and, in the conditionally secure setting only, zero-knowledge proofs
of compliant negotiation; the unconditionally secure setting rests
on different techniques (Section~\ref{sec:MPC-techniques}).

\section{Related Work}
\label{sec:related}
Standard MPC literature is too large to survey here.
Section~\ref{sec:MPC-techniques} gave a very high level view of its
techniques; otherwise we have engaged with its implicit assumption
rather than its constructions. Several adjacent threads are worth
flagging.

\paragraph{Private function evaluation and function hiding.} A
substantial literature considers protocols in which the function
itself is one party's private input: private function evaluation
(PFE) and function-hiding functional encryption are
representatives~\cite{mohassel-sadeghian,bishop-jain-kowalczyk}.
The setting is structurally different from ours: PFE typically takes
the function as known to one party and hidden from another; we want
a function that is hidden from \emph{both} after selection, jointly
selected from a structured family. PFE could be a component of an
\textsc{fpmpc} protocol, but it does not do the selection.

\paragraph{Privacy-preserving and hidden-policy negotiation.} At the
workshop we were asked how this work differs from privacy-preserving
negotiation and from negotiation under hidden policies. In trust
negotiation with hidden credentials and hidden
policies~\cite{frikken-li-atallah-trust}, each side keeps its
credentials and its access policies secret, and both learn whether
the requested access can be granted. The question that is decided
is fixed in advance. Closest to our setting is the private contract
negotiation of Frikken and Atallah~\cite{frikken-atallah-contract}:
two parties with private constraints on the clauses of a contract
use secure function evaluation to find out whether an agreement is
possible and, if so, to compute one that is acceptable to both and
fairly chosen. There the agreed contract is the output, and both
parties see it. In \textsc{fpmpc} what is selected is a function. It
stays hidden from both parties, up to what the output implies
(Section~\ref{sec:fpmpc-limits}), and only its value on their private
inputs is delivered. Hiding both the policy and the outcome of the
negotiation is what we consider important.

\paragraph{Game-theoretic and rational MPC} A line of work
explicitly models parties as rational agents and asks what
equilibria are reachable~\cite{halpern-teague}; subsequent work has
shown that the reachable equilibria depend on the nature of what is
being computed, with cooperative outcomes reachable in cases the
original model did not cover~\cite{DesmedtSlinko19}. This thread is
closer to our framing in that it admits parties have preferences.
It differs in that it typically assumes a fixed $f$ and asks
whether parties will participate, rather than asking which $f$ from
a family will be selected. We see the two as complementary; an
integrated treatment is a natural next step.

\paragraph{Access control and policy languages.}
A systems-security reader may ask whether function-selection is
just access control with extra steps: authorization frameworks
(XACML, OPA, Cedar) and capability systems also select which
operation to permit given who is asking. They address an adjacent
but different problem.

In a typical access-control deployment, \emph{the policy itself is
known} to the policy decision point and often to both subject and
resource owner: a request arrives, a policy is consulted, an
allow/deny is returned. The leakage profile is roughly the opposite
of what \textsc{fpmpc} addresses. In \textsc{fpmpc} we want neither party to
learn the other's willingness family or preference order (the
policies, in access-control terms) because those policies are
themselves sensitive (Section~\ref{sec:apps}).

Standard policy languages, then, address authorization under
\emph{transparent} policies; \textsc{fpmpc} addresses authorization under
\emph{opaque} policies that are themselves part of the privacy
budget. A
cryptographic strand within this area, attribute-based and predicate
encryption~\cite{sahai-waters,katz-sahai-waters}, is closer to
\textsc{fpmpc} in spirit: those primitives hide a predicate from one
side of the encrypt/decrypt boundary. \textsc{fpmpc} additionally hides
the predicate from \emph{both} parties after selection, which is a
strictly stronger requirement.

\paragraph{Privacy theory: contextual integrity and boundary
regulation.} The pair-relative observation of Section~\ref{sec:relative}
is under-recognized in cryptography but well developed in privacy
theory, in Nissenbaum's contextual
integrity~\cite{nissenbaum04,nissenbaum10}; the genomic case of
Section~\ref{sec:apps-genomic} is a near-canonical instance. The theory
supplies what our formalism currently takes as given: the provenance
of the family, generated by contextual norms rather than arriving
exogenously and fully formed. Contextual integrity will not hand us a formal model, but
it constrains what the model must capture, and it explains why
problems 1 and 5 of Section~\ref{sec:open} are hard: the
relative-preference modeling problem is known-hard in a neighboring
field, not fresh. For the dynamically constructed families of
Section~\ref{sec:apps-agents}, the boundary-regulation lineage is the
closer pointer~\cite{altman75,petronio02}.

\section{Open Problems}
\label{sec:open}
We list the questions we consider open. Several were raised or
sharpened in the workshop discussion.

\begin{enumerate}
\item \textbf{The right formal object.} We have spoken loosely of
  ``willingness families'' and ``partial orders.'' What is the
  right algebraic object? Lattices? Distributions over partial
  orders? Something else? The families may also be non-enumerable
  ex ante: in the agent setting of Section~\ref{sec:apps-agents} they are
  partly generated by the interaction itself. How much of a real
  negotiation can be captured at all (Section~\ref{sec:mediation}) belongs
  to the same question.
\item \textbf{Composability, iteration, and adaptive attacks.} Does
  $\mathsf{Negotiate}$ compose under the standard cryptographic
  notions of composition? Single-shot \textsc{fpmpc} hides negotiation
  leakage relative to one invocation; real negotiations are iterated
  (Section~\ref{sec:apps-vuln}), and a counterparty can adaptively choose
  contexts to probe the shape of $\mathcal{F}_A^B$ or $\preceq_A^B$
  over time. Repeated negotiation is oracle access to the
  willingness family: each invocation is a chosen-context query, in
  the spirit of adaptive attack models in cryptanalysis. The
  simplest query is already an attack: submitting the singleton
  family $\mathcal{F}_A = \{f\}$ turns the $\bot$/non-$\bot$ outcome
  into a membership query on $\mathcal{F}_B$. Strategic construction
  of one's own family ties this problem to the next. Inference
  Control (Section~\ref{sec:fpmpc-limits}) met the same difficulty, a questioner who combines the
  answers to several queries~\cite{Denning82}, and is a place to
  start.
\item \textbf{Truthfulness and strategic submission.} The definition
  of Section~\ref{sec:fpmpc-def} assumes parties submit their true $\theta_i$
  to $\mathsf{Negotiate}$. The parties in the applications of
  Section~\ref{sec:apps} are strategic: a researcher may misrepresent their
  willingness in a disclosure negotiation, a SOC may misrepresent
  which indicators it will share, a candidate may overstate alternative
  offers. What does it mean for a party to \emph{truthfully} submit
  a willingness family or preference order to $\mathsf{Negotiate}$?
  Is there a mechanism-design
  layer~\cite{abraham-dolev-gonen-halpern} that makes truthful
  submission rational? Under the mandates of
  Section~\ref{sec:discussion}, unwilling participation makes the question
  concrete rather than hypothetical (Section~\ref{sec:fpmpc-def}).
\item \textbf{Realizability.} Under what assumptions can
  $\mathsf{Negotiate}$ be realized efficiently? Generic MPC
  suffices in principle (Section~\ref{sec:tech-secret-f}), but the cost of
  treating the selection rule as a generic circuit is likely
  prohibitive. Are there special selection rules that admit
  dedicated efficient protocols? Are there primitives built for a
  family of functions rather than for a single one?
\item \textbf{The relative-preference modeling problem.} How should
  the dependence of $\mathcal{F}_A$ and $\preceq_A$ on the
  counterparty's identity be modeled? In particular, what
  protections does the counterparty's identity require?
\item \textbf{Output-structure design.} What is the principled
  account of choosing among ``return a function value,''
  ``return a yes-but-inconvenient signal,'' and ``return $\bot$''?
  Is there a unifying parameter, e.g., a leakage budget, and can a
  security check function (Section~\ref{sec:fpmpc-limits}) enforce
  it?
\item \textbf{Empirical grounding.} Which of the application areas
  in Section~\ref{sec:apps} are most amenable to a real deployment study,
  and where does the cooperative/adversarial boundary of
  Section~\ref{sec:regimes} lie in practice? The IoT/smart-meter context
  appears particularly tractable on practical and regulatory
  grounds. Pay-transparency compliance is the near-term instance:
  the willingness families are legible and the mandate already
  exists (Section~\ref{sec:discussion}).
\item \textbf{Auditable \textsc{fpmpc}.} Where a mandate is enforced by
  audit (Section~\ref{sec:discussion}), the auditor needs visibility and
  the parties need the transcript to add nothing beyond the output.
  Can the two be reconciled, by designated-auditor selective
  disclosure, by proofs of compliant negotiation in the
  conditionally secure setting, or by some other route, and at what
  cost to which guarantee?
\item \textbf{Agreeing on the selection rule.} The random choice of
  Section~\ref{sec:tech-secret-f} is a default that favors neither party.
  When parties want different rules, agreeing on one is itself a
  negotiation (Section~\ref{sec:pre-negotiation}). Where does this stop,
  and what does it leak?
\item \textbf{More than two parties.} With a coordinator or several
  affected vendors (Section~\ref{sec:apps-vuln}), there are more than two
  parties. Which selection rules extend to that case?
\end{enumerate}

\section{Conclusion}
\label{sec:conclusion}
MPC assumes that the function to be computed has been agreed on
before the protocol starts. We argued that reaching this agreement
is itself a privacy-sensitive step. What a party is willing to
compute, and what it prefers, tells the other side something it can
use, and the party it has to be hidden from is the counterparty, the
same party one needs in order to get any output at all. Where the
parties cooperate, as in the deployments of MPC so far, the function
can be settled in the open, by joint governance. Where the choice
of function is itself sensitive, as between a researcher and a
vendor who negotiate the disclosure of a vulnerability, it cannot,
and the selection has to be brought inside the security model.

One of the most used apps today is Microsoft's calendar, which does
not use MPC. However, using MPC in such a setting would not
necessarily result in the scheduling of meetings at a convenient
time. Our approach allows parties to express preferences. To
achieve this we proposed Fully-Private MPC, which selects a function
secretly and then executes this function. A party that is unwilling
can refuse without deviating from the protocol.

Finally, the calendar was only used as an example. There are many
other scenarios where parties need to interact and agree, such as
those of Section~\ref{sec:apps}, or real estate and inheritance,
where a mediator is relied upon today (Section~\ref{sec:mediation}).

Much is left open (Section~\ref{sec:open}). We gave a first
definition and a generic way to realize it, not an efficient
protocol. The definition assumes that parties submit their families
and rankings truthfully and that the negotiation is run once;
strategic submission and probing over repeated runs are not covered.
The right formal object for families and rankings, their dependence
on the counterparty, what the output should disclose, the agreement
on the selection rule, and the case of more than two parties are
open as well. So are two questions of practice: where the
cooperative regime ends and the adversarial one begins, and whether
an auditor can check a negotiation whose transcript adds nothing
beyond the output.

We do not believe that the change in approach we propose is
contentious in principle. We do believe it has not been made, and
that giving it a name and a structure may matter more than any
individual technical result that follows from it.

\begin{acks}
We thank our shepherd, Ingolf Becker, the anonymous referees, and
the participants of NSPW 2026, whose questions are taken up
throughout this paper.
\end{acks}

\section*{Declaration on Generative AI Use}
Portions of the prose of this paper were edited with
the assistance of large-language-model tools under the authors'
direction. All claims, technical content, and final wording are the
authors' responsibility.

\bibliographystyle{ACM-Reference-Format}
\bibliography{paper}

\end{document}